\documentclass[10pt,a4paper,twocolumn]{article}
\usepackage[hmargin=1.9cm,vmargin=1.7cm,columnsep=0.6cm]{geometry}
\usepackage{amsmath,amssymb,graphicx}
\usepackage[T1]{fontenc}
\usepackage{lmodern,microtype}
\usepackage[font=small,labelfont=bf]{caption}
\usepackage{titlesec,needspace}
\titleformat{\paragraph}[runin]{\normalfont\itshape}{}{0pt}{}[.---]
\titlespacing{\paragraph}{0pt}{5pt}{0pt}
\titlespacing*{\section}{0pt}{8pt}{4pt}
\begin{document}
\twocolumn[
\begin{center}
{\Large\bfseries  Spinning a superconducting diode: a mechanical fluxoid ratchet\par}
\vspace{6pt}
{\normalsize Denis Kochan$^{1,2}$\par}
\vspace{2pt}
{\small\itshape $^{1}$Department of Physics and Center for Quantum Frontiers of Research and Technology (QFort),\\ National Cheng Kung University, Tainan 70101, Taiwan\par
$^{2}$Institute of Physics, Slovak Academy of Sciences, 84511 Bratislava, Slovakia\par}
\vspace{6pt}
\begin{minipage}{0.88\textwidth}\small
We propose a mechanical probe of the superconducting diode effect: a superconducting ring closed by a nonreciprocal Josephson junction, which acts as a ratchet for rotation. Rotation couples to the mass of the Cooper pairs and induces a circulating current, and phase slips occur at different angular velocities $\Omega_+$ and $\Omega_-$ for the two senses of rotation. Their normalized difference $(\Omega_+-\Omega_-)/(\Omega_++\Omega_-)$ approaches the diode efficiency $\eta$. Alternatively, a symmetric rotational oscillation of slowly decreasing amplitude leaves the ring at rest with a persistent current $I_{\rm rest}\simeq\eta\bar I_c$, where $\bar I_c$ is the mean critical current. Both measurements require neither transport leads nor an applied magnetic driving field, and the second is read after the motion has ceased. For a ring of 5 mm radius and microampere critical currents, the required angular velocities are tens of radians per second and the remanent magnetic signal is tens of picotesla.
\end{minipage}
\end{center}\vspace{4pt}
]
\setlength{\abovedisplayskip}{6pt plus 2pt minus 2pt}
\setlength{\belowdisplayskip}{6pt plus 2pt minus 2pt}
\setlength{\abovedisplayshortskip}{3pt plus 2pt}
\setlength{\belowdisplayshortskip}{4pt plus 2pt minus 1pt}

\paragraph{Introduction}
A superconducting diode carries different critical currents in opposite directions \cite{Ando2020,Baumgartner2022,Wu2022,Nadeem2023}. Denoting their positive magnitudes by $I_c^+$ and $I_c^-$, the diode efficiency is
\begin{equation}\label{eq:eta}
 \eta=\frac{I_c^+-I_c^-}{I_c^++I_c^-}.
\end{equation}
Its determination usually requires passing a current through the superconductor until dissipation sets in. Magnetic fields, when used to break time-reversal symmetry, can also introduce nonreciprocity through vortices, screening and edges \cite{Hou2023}. It is therefore desirable to have a probe that needs neither current injection nor a magnetic field to drive the current.

\begin{figure*}[t]
\centering
\includegraphics[width=0.96\textwidth]{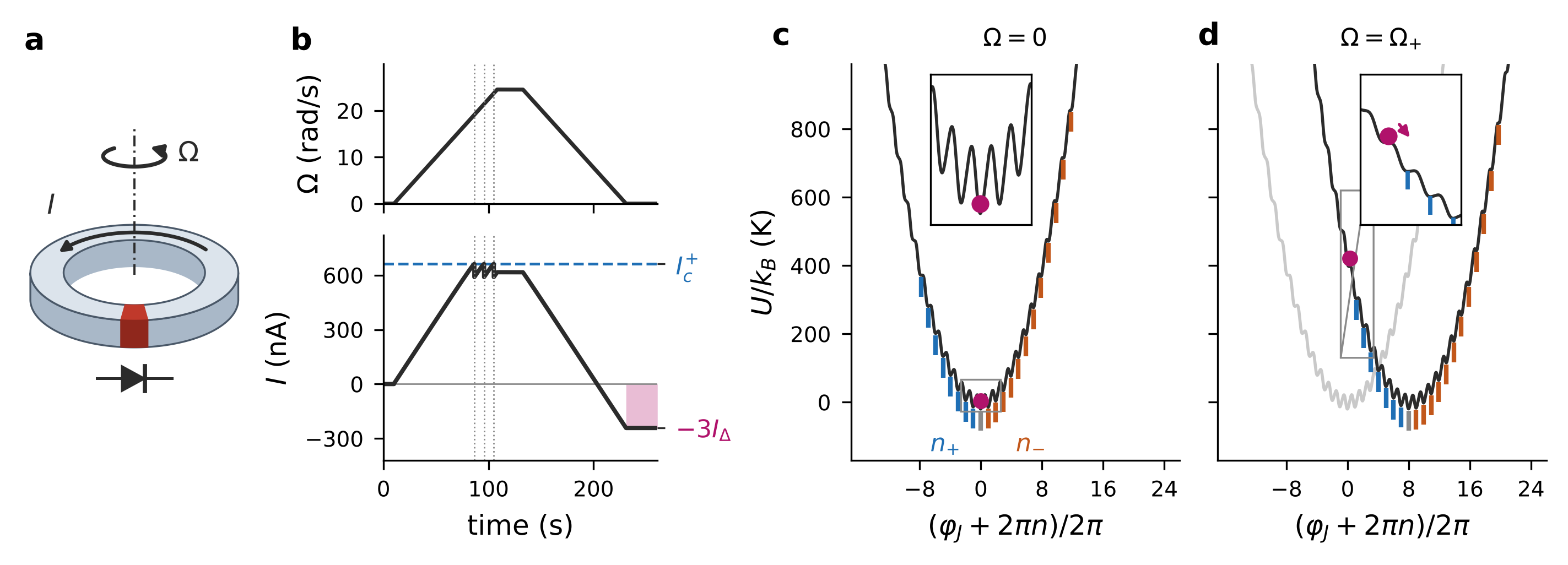}
\caption{Mechanical control of fluxoid states. (a) A superconducting ring interrupted by a nonreciprocal Josephson junction (red). (b) Spin-up at 0.25 rad/s$^2$ and subsequent deceleration: three phase slips leave approximately $-3I_\Delta$ at rest (shaded). (c) The Josephson and inductive energy at rest, with approximately $n_\pm=I_c^\pm/I_\Delta$ wells on the respective sides of the minimum (blue and orange ticks); the dot marks the state of the ring. (d) Rotation shifts the parabola (grey: at rest) until the initial well disappears and the system relaxes to the next well. Insets: details of the occupied wells. Parameters as in the text.}
\label{fig:U}
\end{figure*}

Mechanical rotation provides such a possibility. Like a magnetic field, it is odd under time reversal, but it couples to the mass of the Cooper pairs rather than to their charge.
The coupling of rotation to the superconducting condensate is well established through the London moment \cite{London1950,Hildebrandt1964,Tate1989,Zimmerman1965}. The effect of motion on Josephson interferometers has also been studied \cite{Fischer2001,Konschelle2015}, as have phase slips induced by rotating weak links in neutral superfluids \cite{Wright2013,Eckel2014}. We exploit these phenomena in a superconducting ring interrupted by a Josephson diode [Fig.~\ref{fig:U}(a)]. The symmetry breaking that makes the diode remains internal to the junction, and only the bias is mechanical. The idea is to induce a current mechanically and obtain $\eta$ either from the onset of phase slips or from the current retained when the ring stops.
The ring thereby acts as a fluxoid ratchet, a rectifier of mechanical rotation: it converts a symmetric oscillation into a persistent current whose sign is set by the polarity of the diode. Unlike voltage rectification in a driven SQUID ratchet \cite{Zapata1996}, this current is read after termination of the drive.

\paragraph{Rotation-induced current}
Consider a superconducting ring of radius $R$ and inductance $L$, rotating with angular velocity $\boldsymbol\Omega$ about its normal. In the rotating frame, the Hamiltonian for a Cooper pair of mass $M=2m$ and charge $q=-2e$ is
\begin{equation}\label{eq:H}
 H'=\frac{(\mathbf p-q\mathbf A-M\boldsymbol\Omega\times\mathbf r)^2}{2M}
 -\frac{M}{2}|\boldsymbol\Omega\times\mathbf r|^2+qV',
\end{equation}
where $V'$ is the electric potential in that frame. The electromagnetic and Coriolis gauge terms are $q\mathbf A$ and $M\boldsymbol\Omega\times\mathbf r$, respectively. For a condensate of phase $\theta$, the superfluid velocity relative to the lattice is
\begin{equation}\label{eq:vs}
 M\mathbf v_s=\hbar\nabla\theta-q\mathbf A-M\boldsymbol\Omega\times\mathbf r.
\end{equation}
Integrate Eq.~\eqref{eq:vs} along a contour through the ring and junction. In a wire thick compared with the penetration depth, the contour runs deep inside the wire, where $\mathbf v_s\simeq0$. The gauge-invariant phase
$\varphi_J=-\tfrac{M}{\hbar}\int_{\rm J}\mathbf v_s\cdot d\mathbf l$
accumulates across the junction; the sign corresponds to conventional current along the contour. Since $\oint\nabla\theta\cdot d\mathbf l=2\pi n$, integrating Eq.~\eqref{eq:vs} gives
\[
 2\pi n=-\varphi_J+\frac{q\Phi}{\hbar}
                 +\frac{2\pi M R^2\Omega}{\hbar},
\]
where $\Phi=\oint\mathbf A\cdot d\mathbf l$ is the magnetic flux. Thus, the fluxoid condition is
\begin{equation}\label{eq:closure}
 \varphi_J+2\pi\frac{\Phi}{\Phi_0}=2\pi\left(\frac{\Omega}{\Omega_0}-n\right),
 \qquad \Omega_0=\frac{\hbar}{2mR^2},
\end{equation}
where $\Phi_0=h/2e$ and $n$ is an integer. In the absence of an applied magnetic field, $\Phi=LI$ for a wire much thinner than $R$, so that
\begin{equation}\label{eq:ladder}
 I=I_\Delta\left(\frac{\Omega}{\Omega_0}-n-\frac{\varphi_J}{2\pi}\right),
 \qquad I_\Delta=\frac{\Phi_0}{L}.
\end{equation}
Apart from the Josephson phase contribution, the current changes by $I_\Delta$ whenever the angular velocity changes by $\Omega_0$ or the fluxoid number changes by one. Choosing $-\pi<\varphi_J\leq\pi$, the phase contribution is at most half a step, and is small if $I_c^\pm\gg I_\Delta$.

\begin{figure*}[t]
\centering
\includegraphics[width=0.96\textwidth]{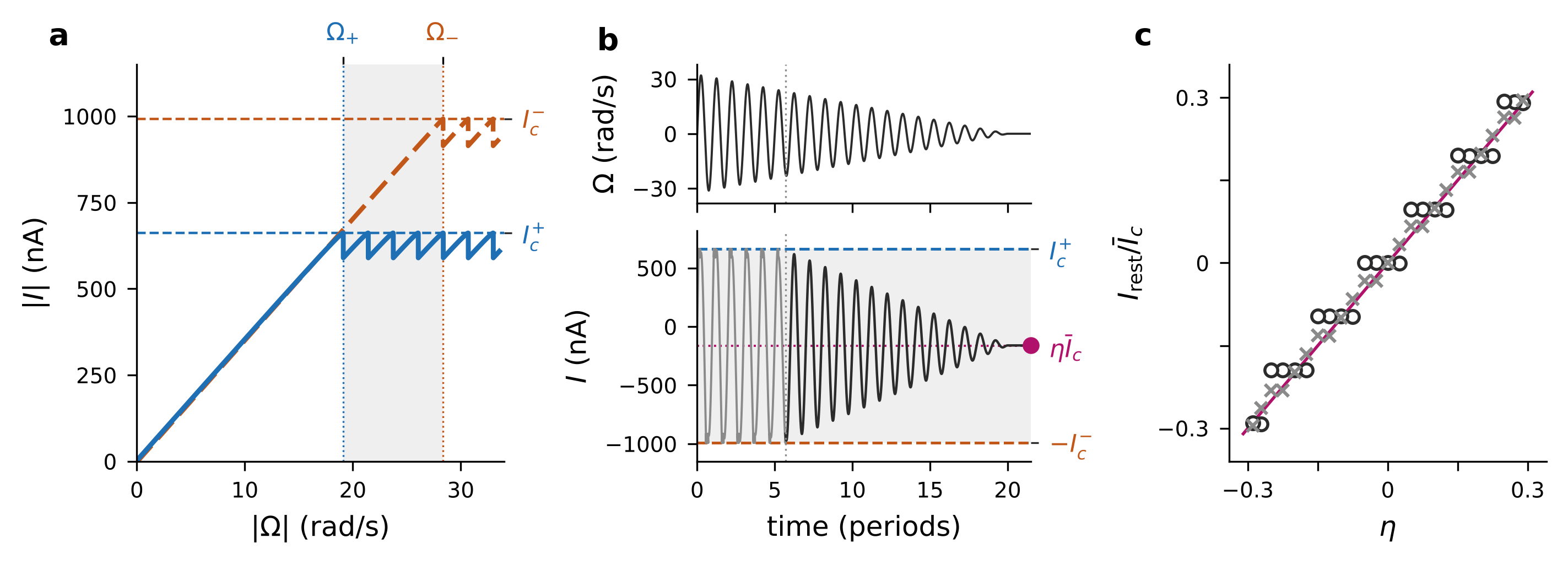}
\caption{Two mechanical measurements of the diode efficiency. (a) Current magnitude during opposite spin-ups (solid and dashed). The first flux jumps at $\Omega_\pm$, which bound the shaded interval, determine $\eta$ via Eq.~\eqref{eq:A}. (b) Rotation with a slowly decaying amplitude and the resulting current. Phase slips limit the current at $I_c^+$ and $-I_c^-$ (shaded band); when they cease (vertical dotted line), a nonzero current remains after the motion stops (dot). (c) Current at rest versus $\eta$ for $2\bar I_c/I_\Delta=20$ (circles) and $60$ (crosses); the line is Eq.~\eqref{eq:B}. The fluxoid-scale deviations decrease with increasing inductance. All panels use overdamped junction dynamics.}
\label{fig:sim}
\end{figure*}

\paragraph{Phase slips and current retention}
At fixed $\Omega$, the potential for the unwrapped phase $\varphi_J+2\pi n$ is
\begin{equation}\label{eq:U}
 U=\frac{LI^2}{2}+\frac{\Phi_0}{2\pi}\int_0^{\varphi_J} I_J(\varphi)\,d\varphi,
\end{equation}
where $I$ is given by Eq.~\eqref{eq:ladder} and $I_J$ is the junction current--phase relation (CPR). The inductive energy is a parabola centered at $2\pi\Omega/\Omega_0$. The periodic Josephson energy produces metastable wells [Figs.~\ref{fig:U}(c,d)] \cite{Silver1967}.
The circulating current comprises the Josephson supercurrent, the resistive current through $R_N$, and the capacitive (displacement) current through $C$ \cite{Stewart1968,McCumber1968}:
\begin{equation}\label{eq:motion}
 I=I_J(\varphi_J)+\frac{\Phi_0}{2\pi}\frac{\dot\varphi_J}{R_N}
             +\frac{\Phi_0}{2\pi}C\ddot\varphi_J.
\end{equation}
With Eq.~\eqref{eq:ladder} this is the equation of motion $(\Phi_0/2\pi)^2(C\ddot\varphi_J+\dot\varphi_J/R_N)=-\partial U/\partial\varphi_J$; we use its overdamped limit (see estimates below). Upon increasing $\Omega$, the occupied well disappears near $I=I_c^+$ and the fluxoid number increases by one, reducing the current by approximately $I_\Delta$. Strictly, the well disappears at $I'_J(\varphi_J)=-I_\Delta/(2\pi)$ rather than at $I'_J=0$; the distinction becomes small for $I_c^\pm\gg I_\Delta$. On reducing $\Omega$, the system stays in its new well unless the opposite switching threshold is reached. The ring can therefore retain a current when brought back to rest [Fig.~\ref{fig:U}(b)].

\paragraph{Protocol A: two spin-ups}
Prepare the ring in the $n=0$ fluxoid state at rest before each spin-up. Record the first-slip speeds $\Omega_\pm$ in opposite directions via magnetic flux jumps [Fig.~\ref{fig:sim}(a)]. For switching within the principal phase interval, Eq.~\eqref{eq:ladder} gives
\begin{equation}\label{eq:thr}
 I_c^{\pm}\simeq I_\Delta
 \left(\frac{\Omega_{\pm}}{\Omega_0}-\delta_\pm\right),\qquad 0<\delta_\pm<\frac12 ,
\end{equation}
where $\delta_\pm$ is the magnitude of the Josephson phase at switching in units of $2\pi$, about a quarter of a step for a nearly sinusoidal CPR.
The Josephson phase contribution sets the finite-inductance uncertainty in the diode efficiency:
\begin{equation}\label{eq:A}
 \eta=\frac{I_c^+-I_c^-}{I_c^++I_c^-}
 \simeq\frac{\Omega_+-\Omega_-}{\Omega_++\Omega_-}
 \pm\frac{\Phi_0}{2L\bar I_c},
\end{equation}
where $\bar I_c=(I_c^++I_c^-)/2$. The systematic uncertainty thus decreases as $1/L$. It is an upper bound: since $\delta_+\approx\delta_-$, the actual error is closer to $|\eta|\Phi_0/(4L\bar I_c)$.

\Needspace{4\baselineskip}
\paragraph{Protocol B: measurement at rest}
Let the ring execute a rotational oscillation $\Omega(t)=\Omega_m(t)\sin\omega t$ with amplitude slowly decreasing from a sufficiently large value. Between slips, Eq.~\eqref{eq:ladder} gives a current oscillation of amplitude $\simeq I_\Delta\Omega_m/\Omega_0$ about $I_{\rm rest}$, the current that would remain if the motion stopped. For the oscillation to fit between the switching currents,
\begin{equation}\label{eq:window}
 -I_c^-+I_\Delta\frac{\Omega_m}{\Omega_0}\ \lesssim\ I_{\rm rest}\ \lesssim\ I_c^+-I_\Delta\frac{\Omega_m}{\Omega_0}.
\end{equation}
An analogous window was obtained for an ac-current-biased Josephson diode \cite{Souto2024}. Here, the dc offset is selected by the isolated ring through fluxoid changes rather than imposed by a current source.

Initially, slips occur at both extremities. As the amplitude decreases, the current eventually fits within the critical currents without slipping [Fig.~\ref{fig:sim}(b)], with its center approximately halfway between $-I_c^-$ and $I_c^+$. Further decay leaves the fluxoid number unchanged and hence, at rest,
\begin{equation}\label{eq:B}
 I_{\rm rest}\simeq\frac{I_c^+-I_c^-}{2}=\eta\bar I_c.
\end{equation}

\Needspace{3\baselineskip}
In the quasistatic limit, the selected fluxoid number (relative to the initially prepared state) is the nearest integer to $(\Omega_--\Omega_+)/2\Omega_0$, provided slips take the system to adjacent wells. Thus the two protocols can be checked against each other even at finite inductance. The finite current step sets the resolution [Fig.~\ref{fig:sim}(c)]. For determination of $\eta$, $\bar I_c$ may be inferred from the mean switching velocity in Protocol A. A reciprocal junction leaves no systematic remanent diode signal. The final state is metastable; the drive supplies its stored energy.

\paragraph{Feasibility estimates}
For $R=5$ mm and a wire radius of $0.1$ mm, the inductance is $L\simeq25$ nH, giving $\Omega_0=2.32$ rad/s and $I_\Delta=82.7$ nA. In Figs.~\ref{fig:U} and \ref{fig:sim} we use $I_J(\varphi)=\bar I_c(\sin\varphi+0.2\cos2\varphi)$ with $\bar I_c=0.827~\mu$A, so $I_c^+=0.66~\mu$A, $I_c^-=0.99~\mu$A and $\eta=-0.20$. The first slips at 19.1 and 28.4 rad/s yield $\eta\simeq-0.195$; the fading oscillation leaves $I_{\rm rest}\simeq-0.16~\mu$A. A peak speed of 35 rad/s corresponds to a 10 Hz torsional oscillation of angular amplitude $0.56$ rad. Doubling $R$ at fixed wire radius gives $L\simeq59$ nH, $I_\Delta\simeq35$ nA and switching speeds of about 11 and 16.5 rad/s.

The field at the ring center is $\mu_0I/(2R)$, about 10 pT per step and 20 pT at rest in this example. A coaxial pickup loop (radius $0.5$ mm) intercepts $\simeq4\times10^{-3}\Phi_0$ per step. Even assuming only 1\% flux transfer to the SQUID, the signal is $40\times10^{-6}\Phi_0$, to be compared with a reported flux noise of $2.5\times10^{-6}\Phi_0/\sqrt{\mathrm{Hz}}$ at 10 Hz \cite{Huber2008}. Magnetic readout of rotating superconductors has been demonstrated \cite{Tate1989,Everitt2011}. The field equivalent to one flux quantum through the ring is 26 pT, so stable background flux is essential. The London field is below $0.4$ nT here; a stationary superconducting shield avoids its own London moment.

To favor capture in adjacent wells, we take the overdamped regime $\beta_c=2\pi\bar I_c R_N^2C/\Phi_0\ll1$. For an illustrative $R_N=10~\Omega$, this requires $C\ll4$ pF; taking $C=100$ fF gives $\beta_c\simeq0.025$, justifying neglect of the capacitive term in Eq.~\eqref{eq:motion}. The characteristic phase relaxation time away from switching, $\Phi_0/(2\pi\bar I_c R_N)\simeq40$~ps is much shorter than the mechanical period. The escape barrier of the remanent state is $\Delta U/k_B\simeq31$ K. An Arrhenius estimate $\tau\sim[\Phi_0/(\bar I_cR_N)]\exp(\Delta U/k_BT)$ gives a lifetime of order 2 h at 1 K but 1 ms at 2 K. Thermal activation also shifts the switching thresholds \cite{Kurkijarvi1972,Fulton1974}: a Kramers estimate for this example gives an apparent $\eta$ of $-0.19$ at 20 mK and $-0.175$ at 100 mK, a larger error than that of Eq.~\eqref{eq:A}. Operation well below 1 K is thus desirable. Residual flux and anomalous phase offsets require calibration \cite{Buzdin2008,Guarcello2020}; zero-field operation presumes a junction already nonreciprocal at zero applied field \cite{Wu2022}.

\paragraph{Conclusions}
Rotation is a time-reversal-odd bias that couples to the mass of the Cooper pairs rather than to their charge, and the ring is a device in which this coupling leaves a lasting record.
The same protocols can first be tested by changing an applied flux (distinct from fast-drive CPR spectroscopy \cite{Yerin2026}); rotation supplies the bias without an applied magnetic driving field. The first protocol determines the diode efficiency through two angular velocities, whereas the second converts the diode asymmetry into a persistent current that can be read on a stationary sample. Reversing the diode polarity should reverse this remanent signal under the same mechanical excitation. The proposal therefore turns superconducting nonreciprocity into a readily identifiable mechanical switching asymmetry or magnetic memory, without injecting a transport current.

\paragraph{Acknowledgments}
The author acknowledges support from the Taiwan National Science and Technology Council (Grant No.~114-2112-M-006-034-MY3), the Slovak Academy of Sciences (Project IMPULZ-2021-26 SUPERSPIN), and the Slovak Research and Development Agency (Contract No.~APVV-24-0134).

\end{document}